\documentclass[12pt,a4paper]{article}
\usepackage{times}
\usepackage{amsmath,amssymb,amsthm,mathtools}
\usepackage{microtype}
\usepackage{booktabs}
\usepackage{enumitem}
\usepackage[hidelinks]{hyperref}
\usepackage[numbers,sort&compress]{natbib}
\usepackage{orcidlink}

\newtheorem{theorem}{Theorem}
\newtheorem{lemma}[theorem]{Lemma}
\newtheorem{proposition}[theorem]{Proposition}
\newtheorem{observation}[theorem]{Observation}
\newtheorem{corollary}[theorem]{Corollary}
\theoremstyle{definition}
\newtheorem{definition}{Definition}
\newtheorem{example}{Example}
\theoremstyle{remark}

\newcommand{\R}{\mathcal R}
\newcommand{\Greedy}{\mathcal G}
\newcommand{\score}{\operatorname{sc}}
\newcommand{\WC}{\textup{\textsc{Well-Covered Election}}}
\newcommand{\NWC}{\textup{\textsc{Non-Well-Covered Election}}}
\newcommand{\coNP}{\ensuremath{\mathrm{coNP}}}
\newcommand{\FPT}{\ensuremath{\mathrm{FPT}}}
\newcommand{\W}{\ensuremath{\mathrm{W}}}
\newcommand{\coW}{\ensuremath{\mathrm{co\mbox{-}W}}}
\newcommand{\AV}{\ensuremath{\mathrm{AV}}}
\newcommand{\PAV}{\ensuremath{\mathrm{PAV}}}
\newcommand{\CCAV}{\ensuremath{\mathrm{CCAV}}}
\newcommand{\poly}{\operatorname{poly}}

\usepackage{geometry}
\title{Greedy Exactness in Approval-Based Multiwinner Voting:\\ Recognizing Well-Covered Elections}
\author{
    Yongjie Yang\,\orcidlink{0000-0002-7731-6818}\\[3pt]
    \small\href{mailto:yyongjiecs@gmail.com}{\texttt{yyongjiecs@gmail.com}}
}
\date{}

\begin{document}
\maketitle

\begin{abstract}
Sequential Thiele rules are polynomial-time greedy counterparts
of Thiele rules in approval-based multiwinner voting. We study
when they are exact: an election is \emph{well-covered} with
respect to a Thiele rule at a given committee size if every
committee obtainable by its sequential variant maximizes the
Thiele score. For fixed Thiele rules with nonnegative,
nonincreasing, polynomial-time computable rational marginal
weights, we show that recognizing well-covered elections is
trivial for constant weights and \coNP-complete otherwise,
even when greedy choices are unique. For nonconstant diminishing
weights, the problem is also \coW[2]-hard with respect to the
committee size, even when an optimal committee is supplied.
Both hardness results hold under a tight bound on the maximum
ballot size. Our reductions reveal a connection between
well-covered elections and maximal independent sets in graphs.
We complement these results with sufficient conditions based
on laminar approval ballots and laminar candidate supports,
as well as fixed-parameter algorithms based on graph structure
and ballot or candidate types. Finally, the dichotomy extends
to arbitrary normalized nonnegative marginal weight sequences.
\end{abstract}


\section{Introduction}

Approval-based multiwinner voting addresses the selection of a fixed 
number of candidates on the basis of voters' approval ballots. Among 
the most prominent approaches are Thiele rules, which evaluate a 
committee by aggregating voter-specific satisfaction that depends on 
the number of approved committee members. Examples include Approval 
Voting (\AV), Proportional Approval Voting (\PAV), and the 
approval-based Chamberlin--Courant rule (\CCAV). While computing an 
optimal committee is straightforward for \AV, it is computationally 
intractable for many other Thiele rules 
\citep{AzizEtAl2015,SkowronEtAl2016,LacknerSkowron2023,DBLP:journals/aamas/YangW23}. 
One approach to circumventing this computational difficulty is to 
restrict attention to structured preference domains 
\citep{DBLP:conf/ijcai/ElkindL15,DBLP:conf/ijcai/Yang19a}. However, winner determination for both \PAV\ and \CCAV\
remains NP-hard even on certain highly structured
preference domains \citep{DBLP:conf/ijcai/Yang19a}. 

An alternative approach is to select candidates sequentially, adding 
in each round a candidate whose inclusion yields the greatest increase 
in the Thiele score. The resulting sequential Thiele rules are 
efficiently computable under a fixed polynomial-time tie-breaking 
procedure. For Thiele rules with nonnegative, nonincreasing marginal 
weights, their sequential variants yield a $(1-1/e)$-approximation of 
the optimal Thiele score, owing to the monotonicity and submodularity 
of the underlying scoring functions \citep{NemhauserEtAl1978}. 
However, the computational advantage of sequential Thiele rules may 
come at the expense of optimality and desirable axiomatic properties. 
For instance, while \PAV\ satisfies extended justified representation, 
its sequential variant fails even justified representation 
\citep{AzizEtAl2017}. Moreover, although all Thiele rules satisfy group 
participation, their sequential variants, with the sole exception of 
\AV, fail participation \citep{BullingerEtAl2024}.

These observations motivate a natural instance-specific question: 
under what circumstances can the computational benefits of sequential 
selection be obtained without sacrificing optimality? An important 
complication is that even if a particular greedy run returns an 
optimal committee, another way of resolving ties may lead to a 
suboptimal one. We therefore ask whether every committee obtainable 
by a sequential Thiele rule is also winning under the corresponding 
optimization rule.

This question is related to the study of greedy structures
in combinatorial optimization \citep{CaroEtAl1996}.
A graph is well-covered if all its maximal independent sets
have the same size \citep{Plummer1970}; thus, every procedure
that greedily enlarges an independent set until it becomes
maximal finds a maximum independent set.
Recognizing well-covered graphs is \coNP-complete
\citep{SankaranarayanaStewart1992,ChvatalSlater1993}.
Analogous notions have been studied for domination and other
graph problems, and the complexity of recognizing
well-dominated graphs was recently settled by
\citet{AgrawalEtAl2024}.

Closely related to our research question is the work of
\citet{BodlaenderEtAl1997}, who proved that deciding whether
every execution of the minimum-degree greedy algorithm
returns a maximum independent set is \coNP-complete.
Their results also cover the recognition of graphs on which
every execution achieves a prescribed approximation ratio.
\citet{HemaspaandraRothe1998} subsequently settled the
complexity of the corresponding existential variant.
Inspired by these lines of research, we introduce
\emph{well-covered elections}. In contrast to the graph
notions discussed above, our property concerns solutions
of a prescribed cardinality, and greedy selection proceeds
according to marginal gains in a Thiele scoring function.

The problem studied here differs from the standard problems of winner determination and winner verification. In particular, we do not ask whether a specified committee is optimal, but whether optimality is guaranteed for every outcome of a particular sequential procedure. 
Our problem also differs from detecting ties or counting 
winning committees, as studied by 
\citet{JaneczkoFaliszewski2023}.
Indeed, an election may have many greedy outcomes that
are all optimal, or a unique greedy outcome that is suboptimal.
\citet{JaneczkoFaliszewski2023} proved that deciding whether a sequential Thiele rule
admits a unique winning committee is \coNP-complete for
every 1-concave Thiele rule other than \AV, but is
fixed-parameter tractable with respect to the committee size.
In contrast to tie detection, recognizing well-covered
elections is \coW[2]-hard with respect to the same parameter
for every fixed normalized Thiele rule with nonconstant,
nonnegative, nonincreasing marginal weights, as we show.  
The sensitivity of approval-based voting rules to changes
in approval profiles has also received attention. 
\citet{FaliszewskiEtAl2022} showed that adding or removing
a single approval may completely change the committee
selected by certain sequential rules.
\citet{ZechEtAl2024} investigated the computational
complexity of preserving committee membership after
changes to an approval profile under Thiele rules and
their sequential variants.
In contrast, our question arises within a single election
and compares an optimization rule directly with its
sequential counterpart.

\citet{FitzsimmonsEtAl2025} investigated the parallelizability
of approval-based committee rules and established P-hardness
of winner determination for sequential Thiele rules with
$w_1=1>w_2$, even when tie-breaking is never invoked.
While their work concerns the computational difficulty of
parallelizing sequential rules, ours concerns the difficulty
of certifying the optimality of their outcomes.

Our main contributions are as follows.
\begin{enumerate}[leftmargin=*,itemsep=2pt]
\item We obtain a dichotomy for recognizing well-covered
elections under fixed normalized Thiele rules with
nonnegative, nonincreasing marginal weights.
The problem is trivial for constant marginal weights
and \coNP-complete otherwise. The hardness holds even
if the sequential rule has a unique choice in each round,
and extends to fixed deterministic tie-breaking.
\item For every nonconstant rule with nonincreasing marginal weights, the problem is \coW[2]-hard when parameterized by the committee size, even if an optimal committee is part of the input. The unique-run restriction is separately shown to be \coW[1]-hard. Both constructions use ballots of length at most the index of the first marginal weight differing from the first weight, which is the smallest ballot length for which hardness can hold.
\item We establish an exact connection to well-covered graphs
and independent domination for a class of elections in which
approval ballots encode the edges of a graph. We show that
laminar approval ballots and, separately, laminar candidate
supports guarantee well-coveredness for every committee size.
We also establish fixed-parameter tractability with respect
to the combined parameter of the committee size and $s$ for
elections derived from graphs containing no $K_{s,s}$ as a
subgraph, and give exact algorithms based on candidate types.

\item We extend the dichotomy to normalized Thiele rules with arbitrary nonnegative marginal weights, including those whose first deviation from the first weight is an increase.
\end{enumerate}

\section{Preliminaries}\label{sec:prelim}

An \emph{approval election} is a pair $E=(C,V)$, where $C$ is a finite set of candidates and $V=(A_1,\ldots,A_n)$ is a list of approval ballots, each $A_i\subseteq C$. Identical ballots are permitted and each is counted separately. Empty ballots may be deleted without affecting any result. Write $m=|C|$. A committee of size $k$, where $1\le k\le m$, is a $k$-element subset of $C$. All elections are represented explicitly.

A \emph{marginal weight sequence} is an infinite sequence $w=(w_1,w_2,\ldots)$ of nonnegative rational numbers. We assume throughout that $w_1=1$ and that $w_j$ can be computed exactly, in time polynomial in $j$, including its binary representation. This normalization is without loss of generality when the first weight is positive. We focus on the standard diminishing-weight case $w_j\ge w_{j+1}$ for every $j$; Section~\ref{sec:increasing} drops this assumption. For a fixed $w$, let $f_w(0)=0$ and $f_w(t)=\sum_{j=1}^t w_j$ for $t\ge 1$. For any $S\subseteq C$, define
\[
  \score_w(E,S)=\sum_{i=1}^{n} f_w(|A_i\cap S|).
\]
The \emph{$w$-Thiele rule} returns the collection
\[
  \R_w(E,k)=\arg\max_{S\subseteq C,\,|S|=k}\score_w(E,S).
\]
The rules \AV, \PAV, and \CCAV\ correspond respectively to $w_j=1$, $w_j=1/j$, and $w_j=\mathbf{1}_{j=1}$. These definitions are standard; see, e.g., \citet{LacknerSkowron2023}.

The marginal contribution of a candidate $c\in C\setminus S$ to $S$ is
\[
  \Delta_w(E,c\mid S)
  =\score_w(E,S\cup\{c\})-\score_w(E,S)
  =\sum_{i:c\in A_i} w_{|A_i\cap S|+1}.
\]
An ordered list $(c_1,\ldots,c_k)$ of distinct candidates is a \emph{greedy sequence} if, for every $j\in\{1,\ldots,k\}$, candidate $c_j$ maximizes $\Delta_w(E,c\mid S_{j-1})$ over $c\in C\setminus S_{j-1}$, where $S_j=\{c_1,\ldots,c_j\}$ and $S_0=\varnothing$. The \emph{sequential $w$-Thiele rule} returns the collection $\Greedy_w(E,k)$ of all committees $S_k$ obtainable in this way. In particular, we allow arbitrary tie-breaking in every round. Every greedy sequence can also be realized by a single fixed priority order on the candidates (place the candidates of the sequence first, in their sequence order). When discussing fixed tie-breaking, however, we mean a specific priority order fixed before the procedure runs.

\begin{definition}
An election $E$ is \emph{$w$-well-covered at size $k$} if
\[
  \Greedy_w(E,k)\subseteq \R_w(E,k).
\]
We call $E$ \emph{uniformly $w$-well-covered} if it is $w$-well-covered at every size $k\in\{1,\ldots,m\}$.
\end{definition}

The definition specifies an inclusion, not equality: unreachability of some optimal committees by greedy selection is irrelevant to the guarantee that greedy selection is optimal.

\begin{example}\label{ex:proper}
Consider candidates $a,b,c$, two copies of each of the ballots $\{a,b\}$ and $\{a,c\}$, and one copy of each of $\{b\}$ and $\{c\}$. Under \PAV, each size-two committee has score $6$. Candidate $a$ is the unique first-round choice; the second choice is either $b$ or $c$. Hence the election is \PAV-well-covered at size two, but $\{b,c\}$ is optimal and is not obtainable by the sequential rule.
\end{example}

For each fixed $w$, we study the following decision problem.
\begin{center}
\begin{tabular}{@{}p{0.94\linewidth}@{}}
\toprule
$w$-\WC\\
\midrule
\textbf{Input:} An approval election $E=(C,V)$ and an integer $k$ with $1\le k\le |C|$.\\
\textbf{Question:} Is $E$ $w$-well-covered at size $k$?\\
\bottomrule
\end{tabular}
\end{center}
We denote its complement by $w$-\NWC. We use standard notions of parameterized complexity, in particular the classes \FPT, \W[1], \W[2], and \W[P] (see \citep{CyganEtAl2015}). A problem is \coW[$t$]-hard if its complement is \W[$t$]-hard under parameterized many-one reductions.

For a simple undirected graph $G=(U,F)$, write $N_G(v)$ for the open neighborhood of $v$, $N_G[v]=N_G(v)\cup\{v\}$, and $d_G(v)=|N_G(v)|$. For $S\subseteq U$, let $e_G(S)$ denote the number of edges induced by $S$ and $d_S(v)=|N_G(v)\cap S|$. An independent set is a vertex set inducing no edge. Its maximum possible cardinality is~$\alpha(G)$; the minimum cardinality of an inclusion-maximal independent set is denoted by~$i(G)$. A maximal independent set is precisely an independent dominating set: every vertex outside it has a neighbor in it. A graph is well-covered if $i(G)=\alpha(G)$. The \emph{join} of two graphs on disjoint vertex sets is their disjoint union with every edge between the two vertex sets added.

\section{Basic bounds and a graph representation}\label{sec:graph}
Note that a certificate for a no-instance consists 
of a greedy sequence of length $k$ and a size-$k$ 
committee of strictly greater score. Such a certificate 
can be guessed using $O(k\log m)$ nondeterministic bits 
and verified in polynomial time.

\begin{observation}\label{prop:upper}
For every fixed marginal weight sequence $w$, $w$-\WC\
belongs to \coNP, and its complement belongs to \W[P]
when parameterized by the committee size $k$.
Moreover, if $w$ is constant, every election is uniformly
$w$-well-covered.
\end{observation}

For a nonconstant $w$, let $r$ be the unique positive integer such that
\[
  w_1=\cdots=w_r=1\qquad\text{and}\qquad w_{r+1}\ne 1.
\]
The integer $r$ depends only on the fixed rule. When $w$ is nonincreasing, put $\delta=1-w_{r+1}>0$. If all ballots have length at most $r$ or if $k\le r$, the relevant scores coincide with Approval Voting and well-coveredness is immediate. 

The following construction will establish that the bound
on ballot size is tight. It builds on techniques used in
previous hardness reductions for Thiele rules
\citep{JaneczkoFaliszewski2023,ZechEtAl2024}.
We make the correspondence between graph structures,
Thiele scores, and marginal score gains explicit, allow
controlled perturbations of approval scores, and force
an initial greedy prefix. The construction also applies
to marginal weight sequences that are not necessarily
nonincreasing.

\begin{lemma}[Graph representation]
\label{lem:representation}
Let $G=(U,F)$ be a nonempty simple graph, let $1\le h\le |U|$, let $D\ge\max_{v\in U}d_G(v)$ be a positive integer, and let $L$ be a positive integer. Let $p:U\to\mathbb{Z}_{\ge0}$ be a function. There is an approval election with candidate set $U\cup B$, where $B$ consists of $r-1$ new candidates, and target size $k=h+r-1$, with the following properties:
\begin{enumerate}[label=(\roman*),leftmargin=*]
\item Every optimal committee contains $B$, and every greedy sequence starts with all candidates in $B$, in a unique order.
\item For every $S\subseteq U$,
\begin{equation}\label{eq:graphscore}
\score_w(E,B\cup S)=K+LD|S|+\sum_{v\in S}p(v)-\delta L e_G(S),
\end{equation}
where $K$ is independent of $S$ and $\delta=1-w_{r+1}$ (which may be negative).
\item Every ballot has size at most $r+1$. The number of ballots is polynomial in $|U|$, $D$, $L$, and $\max_v p(v)$, with the rule fixed.
\end{enumerate}
\end{lemma}

\begin{proof}
Start with the following multiset of ballots on $U$:
\begin{itemize}[leftmargin=*,itemsep=0pt]
\item $L$ copies of $\{u,v\}$ for each edge $uv\in F$;
\item $L(D-d_G(v))+p(v)$ copies of $\{v\}$ for each $v\in U$.
\end{itemize}
Call the number of these ballots $M$. Add $B$ to each of them. In addition, for each candidate $b_j\in B$ ($j=1,\ldots,r-1$), introduce $H+j$ voters approving only $b_j$, where $H$ is an integer greater than $M(r+1)\max(1,w_{r+1})$. When $r=1$, no candidates or singleton voters of this last kind are needed.

For any committee, the $M$ extended ballots contribute a total score of at most $M(r+1)\max(1,w_{r+1})$. If a size-$k$ committee omits some $b_j$, it includes at least one candidate from~$U$ that can be replaced by $b_j$. The gain from the private singleton ballots exceeds any possible loss from the extended ballots, so the resulting committee has strictly greater score. This proves that every optimum contains $B$. Before all of $B$ has been selected, an unselected candidate of $B$ has marginal contribution at least $H+1$, whereas the marginal contribution of any candidate in $U$ is at most $M\max(1,w_{r+1})$. The contributions of the extended ballots are identical for all unselected candidates of $B$; their private singleton scores are distinct. Hence the candidates of $B$ are selected first in a unique order.

Once $B$ has been selected, an extended ballot contributes $f_w(r-1)$ plus an additional $1$ for its first selected original candidate, and additionally $w_{r+1}$ for its second, if any. Thus a pair ballot contributes an extra $|S\cap\{u,v\}|-\delta\mathbf{1}_{\{u,v\}\subseteq S}$, while an extended singleton contributes an extra $\mathbf{1}_{v\in S}$. Each $v$ belongs to exactly $Ld_G(v)+L(D-d_G(v))+p(v)=LD+p(v)$ original ballots. Summing establishes~\eqref{eq:graphscore}, with $K=\score_w(E,B)$. Finally, the bound on the ballot length is immediate, and the number of private singleton ballots is polynomial in $M$ because $r$ and the weights are fixed.
\end{proof}

Under the construction of Lemma~\ref{lem:representation}, the greedy choice after $B$ and a set $S\subseteq U$ have been selected is a vertex maximizing
\begin{equation}\label{eq:marginal}
    LD+p(v)-\delta Ld_S(v),\qquad v\in U\setminus S.
\end{equation}
In particular, when $w_{r+1}<1$ and $p\equiv 0$, greedy selection is precisely the procedure that selects a vertex having a minimum number of neighbors among the already selected vertices. An optimal size-$h$ subset of $U$ is a set minimizing its number of induced edges.

\section{Well-covered graphs and elections}\label{sec:wellcovered}

Assume throughout this section that $w_{r+1}<1$. For a graph $G$ and $1\le h\le |U|$, let $E_G$ denote the election constructed by Lemma~\ref{lem:representation} with $L=1$, $D=\max(1,\max_v d_G(v))$, and $p\equiv 0$. Its target size is $k=h+r-1$. When $r=1$, this is simply the election with one ballot per edge and sufficient singleton ballots to ensure that every candidate has the same approval score.

\begin{theorem}\label{thm:characterization}
Let $G$ be a nonempty graph and $1\le h\le\alpha(G)$. Then $E_G$ is $w$-well-covered at size $h+r-1$ if and only if $i(G)\ge h$.
\end{theorem}
\begin{proof}
Because $h\le\alpha(G)$, the minimum number of edges induced by an $h$-vertex set is zero. By Lemma~\ref{lem:representation}, the optimal committees are exactly the sets $B\cup I$ where $I$ is an independent set of cardinality~$h$.

Suppose first that $i(G)\ge h$. After the compulsory prefix $B$, consider any greedy sequence. If its selected vertex set $S$ is independent and has fewer than $h$ vertices, it cannot be maximal independent. Thus some vertex outside $S$ has no neighbor in $S$. Equation~\eqref{eq:marginal} implies that every greedy choice has zero neighbors in $S$. By induction, the sequence selects an independent set of cardinality $h$, so every greedy committee is optimal.

Conversely, suppose $G$ admits a maximal independent set $I$ with $|I|<h$. After selecting $B$, the greedy procedure can select the vertices of $I$ in any order: every next vertex of $I$ has zero neighbors among those already selected and hence maximizes the marginal gain. Because $I$ is maximal, each remaining vertex has a neighbor in $I$. Consequently, the next greedy step creates an induced edge, which persists until the committee reaches its target size. This greedy committee is not optimal.
\end{proof}

\begin{corollary}\label{cor:wellcovered}
A graph $G$ is well-covered if and only if $E_G$ is $w$-well-covered at size $\alpha(G)+r-1$. For $h\le\alpha(G)$, well-coveredness of $E_G$ at size $h+r-1$ is also equivalent to equality of the two winner collections.
\end{corollary}
\begin{proof}
The first claim follows from $i(G)\le\alpha(G)$ and Theorem~\ref{thm:characterization}. For the second, every independent set of size $h$ can be selected greedily in any order after $B$. Hence every optimal committee is a greedy committee.
\end{proof}

The restriction $h\le\alpha(G)$ is essential for the characterization and is not a computational assumption for our subsequent reduction: we will explicitly construct graphs containing a specified independent set of the required size. Note that computing $\alpha(G)$ itself is intractable in general, so the first statement of Corollary~\ref{cor:wellcovered} is a structural equivalence rather than a polynomial-time reduction from recognizing well-covered graphs.

Even a well-covered graph need not give rise to greedy exactness at cardinalities greater than its independence number.

\begin{example}\label{ex:largek}
Let $G$ have vertex set $\{a,b,c,d,e\}$ and edge set $\{ab,ae,bc,bd,cd\}$. The maximal independent sets are $\{a,c\}$, $\{a,d\}$, $\{b,e\}$, $\{c,e\}$, and $\{d,e\}$, so $i(G)=\alpha(G)=2$. At $h=4$, one possible greedy vertex sequence is $(b,e,d,a)$: after $b,e$, the vertices $c,d$ each have one selected neighbor, whereas $a$ has two; after $d$ is selected, both remaining vertices have two selected neighbors. The resulting set induces three edges, but $\{a,c,d,e\}$ induces only two. Thus $E_G$ is not well-covered at size $r+3$, despite $G$ being well-covered. 

Interestingly, for $h=3$, every greedy sequence first
selects an independent pair, and each such pair can be
extended to a triple inducing exactly one edge.
Since $\alpha(G)=2$, this is optimal. Thus, $E_G$ is
$w$-well-covered at size $r+2$, although $i(G)<3$.
This also demonstrates that the equivalence in
Theorem~\ref{thm:characterization} need not hold when
$h>\alpha(G)$.
\end{example}

\subsection{Hardness even with a known optimum}

The graph representation has a useful consequence: hardness need not originate in finding the optimal score. Even if an optimal committee is provided, recognizing whether every greedy outcome is optimal is intractable.

\begin{theorem}\label{thm:W2}
For every fixed $w$ with $w_{r+1}<1$, $w$-\WC\ is \coNP-complete and \coW[2]-hard with respect to the committee size. These results hold even when every ballot has size at most $r+1$ and a winning committee of the $w$-Thiele rule is supplied.
\end{theorem}

\begin{proof}
We reduce from \textsc{Independent Dominating Set}, which
is NP-complete and \W[2]-hard parameterized by the solution
size \citep{DowneyEtAl2006}.
Let $(G,q)$ be an instance with $G=(U,F)$,
$U\ne\varnothing$, and $1\leq q\leq |U|$.
The question is whether $G$ admits an independent dominating
set of cardinality at most $q$.

Let $h=q+1$ and let $G'$ be the join of $G$ and an edgeless
graph on a new set $X$ of $h$ vertices.
Every maximal independent set of $G'$ is either $X$ or
a maximal independent set of $G$. Consequently,
$\alpha(G')\geq h$ and
\[
  i(G')=\min\{i(G),h\}.
\]
It follows that
\[
  i(G')<h
  \quad\Longleftrightarrow\quad
  i(G)\leq q.
\]

Construct $E_{G'}$ as above with target committee size
$k=h+r-1=q+r$.
By~\eqref{eq:graphscore}, $B\cup X$ is an optimal committee
and can therefore be supplied as part of the input.
By Theorem~\ref{thm:characterization}, we have
\[
  i(G)\leq q
  \quad\Longleftrightarrow\quad
  (E_{G'},k)\in w\text{-}\NWC.
\]

The construction takes polynomial time, and the new
parameter is $k=q+r$, where $r$ is a constant.
The ballot-size bound follows from
Lemma~\ref{lem:representation}, and membership in
\coNP\ follows from Observation~\ref{prop:upper}.
\end{proof}

The hardness result in Theorem~\ref{thm:W2} can also be
derived from the hardness construction of
\citet{AlvesEtAl2018} for recognizing well-covered graphs
parameterized by the independence number.
Their construction admits an explicitly known maximum
independent set, allowing us to apply
Corollary~\ref{cor:wellcovered} while supplying an optimal
committee. Our direct reduction from
\textsc{Independent Dominating Set} provides an alternative
way of establishing this connection.

For \PAV\ and \CCAV, $r=1$. The theorem then holds on elections with at most two approvals per voter, equal approval scores for all candidates, and an explicitly known optimal committee. For these two rules (and every rule with $r=1$ and $w_2<1$), in this construction every two-candidate ballot corresponds to an edge of a simple graph and occurs exactly once.

\begin{corollary}\label{cor:W2complete}
Let $w$ be a fixed marginal weight sequence such that
$w_1=\cdots=w_r=1>w_{r+1}$.
Given a graph $G$ together with a specified independent set
of cardinality $h$, deciding whether the associated election
$E_G$ fails to be $w$-well-covered at size $h+r-1$ is
\W[2]-complete parameterized by $h$.
\end{corollary}
\begin{proof}
Hardness follows from the construction in Theorem~\ref{thm:W2} before the translation to an election. For membership, Theorem~\ref{thm:characterization} reduces the question to the existence of an independent dominating set of size at most $h-1$. Introduce a Boolean variable $x_v$ for each vertex $v$. The CNF formula consisting of the clauses
\[
  \bigvee_{u\in N_G[v]} x_u\quad(v\in U),
  \qquad \neg x_u\lor\neg x_v\quad(uv\in F)
\]
has precisely the independent dominating sets as its satisfying assignments (identified with their sets of true variables). Add $h-1$ fresh variables that do not occur in these constraints, or occur only in tautological clauses, and ask for a satisfying assignment of weight exactly $h-1$. The additional variables permit padding an assignment of smaller weight. This is a parameterized reduction to weighted CNF satisfiability, which belongs to \W[2] \citep{CyganEtAl2015}.
\end{proof}

\section{Hardness without ties}\label{sec:unique}

The previous reduction makes extensive use of greedy ties: any maximal independent set can be produced by a suitable ordering. We now show that the recognition problem is hard for a fundamentally different reason even when every greedy round is unambiguous. This strengthens the classical hardness and establishes a separate parameterized lower bound.

\begin{theorem}\label{thm:unique}
For every fixed $w$ with $w_{r+1}<1$, $w$-\WC\ remains \coNP-complete and \coW[1]-hard with respect to the committee size on elections with at most $r+1$ approvals per voter and a unique maximizing candidate in every greedy round. The same hardness holds if an arbitrary fixed priority order is used to break ties and the question is whether the resulting single committee is optimal.
\end{theorem}
\begin{proof}
We reduce from \textsc{Independent Set}, which is NP-complete and \W[1]-complete parameterized by the solution size \citep{CyganEtAl2015}. Let $(G,h)$ be an instance with $G=(U,F)$ and $2\le h\le |U|$. Let $X$ be a disjoint set of $h$ vertices and let $H_X$ be the graph on $X$ having precisely one edge. Construct the join $G'$ of $G$ and $H_X$. Set $N=|U|+h$ and $D=\max(1,\max_v d_{G'}(v))$. Choose a bijection $p:U\cup X\to\{1,\ldots,N\}$ such that $p(x)>p(u)$ for every $x\in X$ and $u\in U$. Choose an integer $L$ with
\begin{equation}\label{eq:scale}
 \delta L>hN,
\end{equation}
where $\delta=1-w_{r+1}>0$. Because $\delta$ is a fixed positive rational, $L$ may be chosen polynomially bounded. Apply Lemma~\ref{lem:representation} to $G'$ with these parameters, obtaining target size $k=h+r-1$.

After the compulsory prefix $B$, Equation~\eqref{eq:marginal} and~\eqref{eq:scale} imply that greedy selection first minimizes the number of selected neighbors and, among vertices attaining the minimum, maximizes $p$. Thus every greedy choice is unique. We claim that all $h$ original candidates selected are in $X$. Initially, every vertex has zero selected neighbors, so the first selected vertex belongs to $X$. Suppose a nonempty proper subset $S\subset X$ has been selected. Each vertex of $U$ has $|S|$ neighbors in $S$, whereas each unselected vertex of $X$ has at most one neighbor in $S$. Since $1\le |S|$, an unselected vertex in $X$ always has at most as many selected neighbors as any vertex of $U$, and has larger $p$ in case of equality. Hence the next choice also belongs to $X$. Induction proves that $B\cup X$ is the unique sequential winner.

We compare its score to all size-$k$ committees. It suffices to consider committees containing $B$, by Lemma~\ref{lem:representation}. Among sets of $h$ vertices, $X$ has the largest sum of $p$-values and induces precisely one edge. If $G$ has an independent set $I$ of size $h$, then $I$ induces no edges; by~\eqref{eq:graphscore} and~\eqref{eq:scale}, $B\cup I$ has strictly greater score than $B\cup X$, regardless of the difference in their priority sums. If $G$ has no independent set of size $h$, neither does $G'$. Indeed, an independent set of size $h\ge2$ in $G'$ must lie entirely on one side of the join, and the side $X$ is not independent. Hence every $h$-vertex set induces at least one edge. Since $X$ has the largest priority sum, $B\cup X$ is optimal. We conclude that
\[
 (G,h)\in\textsc{Independent Set}
 \quad\Longleftrightarrow\quad
 (E,k)\in w\text{-}\NWC.
\]
All parameters are polynomially bounded, and $k=h+r-1$. The construction establishes both lower bounds, independently of any tie-breaking order, as no round contains a tie. Membership in \coNP\ follows from Observation~\ref{prop:upper}; for the fixed-priority version, a certificate is just a committee of strictly greater score than the deterministically computed greedy committee.
\end{proof}

\begin{corollary}[Dichotomy for diminishing weights]\label{cor:dichotomy}
Let $w$ be a fixed nonnegative, nonincreasing rational marginal weight sequence satisfying the assumptions of Section~\ref{sec:prelim}. If $w$ is constant, $w$-\WC\ is trivial. Otherwise it is \coNP-complete, and \coW[2]-hard parameterized by~$k$. If $r$ is the length of the initial constant segment of $w$, hardness holds for ballots of maximum length $r+1$, whereas the problem is trivial if all ballots have length at most $r$.
\end{corollary}

Theorem~\ref{thm:W2} and Theorem~\ref{thm:unique} exhibit two distinct sources of hardness. In the first theorem, an optimal solution is known, but quantification over greedy tie-breaking is intractable. In the second, the greedy outcome is uniquely determined and easy to compute, but certifying its optimality is intractable. In particular, the results do not rely solely on the known hardness of computing a Thiele winner.

\section{Sufficient conditions and exact algorithms}\label{sec:algorithms}

Our hardness results motivate the investigation of domains on which greedy exactness is guaranteed or can be checked efficiently.

\subsection{Laminar approval ballots}

A family of subsets of $C$ is \emph{laminar} if for every two members $A,A'$ at least one of $A\subseteq A'$, $A'\subseteq A$, or $A\cap A'=\varnothing$ holds. Laminar approval ballots generalize party-list elections: voters may approve nested groups of candidates rather than merely identical or disjoint groups. The following result uses the greedy marginal-allocation principle for concave resource allocation (cf. \citep{FedergruenGroenevelt1986}).

\begin{theorem}\label{thm:laminar}
If the distinct nonempty approval ballots of an election form a laminar family, then the election is uniformly $w$-well-covered for every nonnegative, nonincreasing marginal weight sequence~$w$.
\end{theorem}
\begin{proof}
Let $\mathcal L$ be the family of distinct nonempty ballots, augmented by $C$ and every singleton $\{c\}$, $c\in C$. These additions preserve laminarity. Order $\mathcal L$ by set inclusion, so that its Hasse diagram is a rooted tree with root $C$ and singleton leaves; the children of each nonsingleton node partition that node. For each $A\in\mathcal L$, let $m_A$ be the number of voters whose approval ballot equals $A$ (possibly zero).

For $A\in\mathcal L$ and $S\subseteq A$, define the subtree score
\[
 F_A(S)=\sum_{Y\in\mathcal L:\,Y\subseteq A}m_Y f_w(|Y\cap S|),
 \qquad
 g_A(t)=\max_{S\subseteq A:\,|S|=t}F_A(S).
\]
We prove simultaneously by induction on the tree that (i) every greedy sequence for $F_A$, at every feasible length $t$, attains $g_A(t)$; and (ii) the increments $g_A(t)-g_A(t-1)$, $t=1,\ldots,|A|$, are nonincreasing. Both assertions are immediate for a singleton.

Suppose the assertions hold for the children $A_1,\ldots,A_s$ of a nonsingleton $A$. For any $S\subseteq A$,
\[
  F_A(S)=m_A f_w(|S|)+\sum_{j=1}^{s} F_{A_j}(S\cap A_j).
\]
When a greedy step for $F_A$ adds a candidate from child $A_j$, it must be a greedy choice for the objective~$F_{A_j}$ restricted to the already chosen candidates of that child. Indeed, the term $m_A w_{|S|+1}$ is common to all candidates, and the other children are unaffected. By induction, the chosen sequence within each child therefore attains that child's optimal score for its current cardinality. If $t_j=|S\cap A_j|$, the best additional contribution inside child $A_j$, when $t_j<|A_j|$, is exactly $g_{A_j}(t_j+1)-g_{A_j}(t_j)$: extending a locally greedy sequence by a locally greedy choice attains $g_{A_j}(t_j+1)$.

It follows that, apart from the common contribution of node $A$, a greedy step takes the largest currently available increment from the child sequences. Each child's increments are nonincreasing by induction, so the first available increment of a nonexhausted child is at least as large as every later increment from that child. Consequently, after $t$ steps the sum of the chosen child increments equals the sum of the $t$ largest increments in the union of all child sequences, counting multiplicities. This holds regardless of how ties are broken. No allocation of $t$ selections among the children can yield a higher sum. Adding $m_A f_w(t)$ proves assertion (i). Moreover, $g_A(t)-g_A(t-1)$ equals $m_A w_t$ plus the $t$-th largest increment in the union. Both summands are nonincreasing in $t$, establishing assertion (ii).

At the root, $F_C$ is the full Thiele score. Assertion (i) now gives the result for every committee size.
\end{proof}

Laminarity of approval ballots can be checked in polynomial
time by testing every pair of distinct ballots, so
Theorem~\ref{thm:laminar} identifies an efficiently
recognizable domain.

\subsection{Laminar candidate supports}

The condition in Theorem~\ref{thm:laminar} concerns sets of candidates approved by individual voters. There is also a dual notion: for $c\in C$, let $P_c=\{i\in\{1,\ldots,n\}:c\in A_i\}$ denote the set of voters approving~$c$. 
Related notions of laminarity, sometimes subject to
additional cardinality constraints, have been studied
in the context of proportionality and participation
\citep{PetersSkowron2020,BullingerEtAl2024}. 
 We show that this condition also gives rise to greedy exactness.

\begin{theorem}\label{thm:laminar-supports}
If the candidate support sets $\{P_c:c\in C\}$ form a laminar family, then the election is uniformly $w$-well-covered for every nonnegative, nonincreasing marginal weight sequence $w$.
\end{theorem}

\begin{proof}
Fix a committee size $k$ and any greedy sequence. We inductively show that each greedy prefix~$S$ of size at most $k$ is contained in an optimal size-$k$ committee. The statement is immediate for $S=\varnothing$. Suppose it holds for some $S$ with $|S|<k$, let $O\supseteq S$ be optimal, and let $c\notin S$ be the next greedy candidate. If $c\in O$, we are done. Otherwise we show that replacing a candidate $d\in O\setminus S$ by $c$ leaves the score of $O$ unchanged.

First, if there exists $d\in O\setminus S$ with $P_d\subseteq P_c$, take such a $d$. For $Q=O\setminus\{d\}$, every term in $\Delta_w(E,d\mid Q)$ also occurs in $\Delta_w(E,c\mid Q)$, so replacing $d$ by $c$ cannot decrease the score.

Second, if there exists $d\in O\setminus S$ with $P_c\subseteq P_d$, take such a $d$. The greedy choice of $c$ implies $\Delta_w(E,c\mid S)\ge\Delta_w(E,d\mid S)$. The reverse inequality follows from the inclusion of supports and nonnegativity. Thus every voter in $P_d\setminus P_c$ contributes zero to $\Delta_w(E,d\mid S)$. Since $Q=O\setminus\{d\}$ contains $S$ and marginal weights are nonincreasing, these voters also contribute zero to $\Delta_w(E,d\mid Q)$. Consequently, $\Delta_w(E,c\mid Q)=\Delta_w(E,d\mid Q)$.

Finally, if neither inclusion holds for any $d\in O\setminus S$, laminarity ensures that $P_c$ is disjoint from the support of every member of $O\setminus S$. Choose any $d\in O\setminus S$ and set $Q=O\setminus\{d\}$. Disjointness gives $\Delta_w(E,c\mid Q)=\Delta_w(E,c\mid S)$, and diminishing marginal weights give $\Delta_w(E,d\mid Q)\le\Delta_w(E,d\mid S)$. Since $c$ was a greedy choice at $S$, the replacement cannot decrease the score.

In each case optimality of $O$ implies that the new committee is optimal as well, and it contains $S\cup\{c\}$. This proves the induction. Every greedy committee of cardinality $k$ is therefore itself optimal.
\end{proof}

The two laminarity conditions are incomparable. The election with ballots $\{a,b,c\}$, $\{a\}$, and $\{b\}$ has laminar ballots but the supports of $a$ and $b$ intersect without containment. On the other hand, the two ballots $\{a,b\}$ and $\{a,c\}$ yield laminar supports but are not themselves laminar. Thus Theorems~\ref{thm:laminar} and~\ref{thm:laminar-supports} describe genuinely different sufficient conditions.

Even the disjunction of the two laminarity conditions is
not necessary for uniform well-coveredness. Consider an
election with candidates $a$, $b$, and $c$ and three approval
ballots $\{a,b\}$, $\{b,c\}$, and $\{a,c\}$.
Neither the approval ballots nor the candidate supports
form a laminar family. Nevertheless, by symmetry, all
committees of the same cardinality have the same Thiele
score. Hence, the election is uniformly $w$-well-covered
for every nonnegative, nonincreasing marginal weight
sequence $w$.

\subsection{Biclique-free graph-derived elections}
The parameterized complexity of recognizing well-covered
graphs has been investigated by \citet{AlvesEtAl2018},
who established \coW[2]-hardness with respect to the
independence number, and by \citet{AraujoEtAl2019},
who established fixed-parameter tractability with respect
to the combined parameter of independence number and
degeneracy. 
Our result below differs from that of \citet{AraujoEtAl2019}
in that it applies to an arbitrary prescribed cardinality
$h$, rather than the independence number of the graph,
and uses the exclusion of large bicliques instead of
bounded degeneracy.

\begin{proposition}\label{prop:degree}
Let $w$ be a fixed marginal weight sequence such that
$w_1=\cdots=w_r=1>w_{r+1}$.
Given a graph $G=(U,F)$ and positive integers $h$ and $s$
such that $1\leq h\leq |U|$ and $G$ does not contain
$K_{s,s}$ as a subgraph, deciding whether $E_G$ is
$w$-well-covered at size $h+r-1$ is fixed-parameter
tractable with respect to $h+s$.
In particular, the problem is fixed-parameter tractable
with respect to $h$ and the degeneracy of $G$.
\end{proposition}

\begin{proof}
Let $N=|U|$ and let
\[
  M=\binom{2s+h-2}{2s-1}.
\]
Since $G$ does not contain $K_{s,s}$ as a subgraph,
it contains no clique of size $2s$.
By the classical Ramsey bound $R(2s,h)\leq M$,
if $N\geq M$, then $\alpha(G)\geq h$.
By Theorem~\ref{thm:characterization}, it suffices to
determine whether $G$ admits an independent dominating
set of cardinality at most $h-1$.
This can be done in FPT time with respect to $h+s$
by the algorithm of \citet{TelleVillanger2019}.

Otherwise, $N<M$. 
In this case, we can determine the minimum number of edges
induced by an $h$-vertex subset and enumerate all greedily
reachable vertex subsets using~\eqref{eq:marginal}.
By Lemma~\ref{lem:representation}, this suffices to decide
well-coveredness in $O(2^N\cdot\poly(N))$ time, which is
fixed-parameter tractable with respect to $h+s$.

Finally, every $d$-degenerate graph excludes
$K_{d+1,d+1}$ as a subgraph, establishing the last claim.
\end{proof}

\subsection{Candidate-type compression}

Grouping candidates by their approvers is a standard approach to obtaining parameterized algorithms for Thiele rules and their greedy variants (see, e.g., \citep{ZechEtAl2024}). Two candidates have the same \emph{type} if they are approved on exactly the same distinct ballots (equivalently, by exactly the same voters). Write $T_1,\ldots,T_t$ for the equivalence classes and $m_j=|T_j|$. A committee can be represented by its count vector $x\in\mathbb{Z}_{\ge0}^t$, where $x_j$ denotes the number of selected candidates of type $T_j$ and $x_j\le m_j$. Let $|x|=\sum_j x_j$. For any ballot $A_i$ and type $T_j$, either $T_j\subseteq A_i$ or $T_j\cap A_i=\varnothing$. Thus the score of any committee of count vector $x$ is
\[
  F(x)=\sum_{i=1}^n f_w\left(\sum_{j:T_j\subseteq A_i}x_j\right).
\]

\begin{proposition}\label{prop:types}
For every fixed $w$, $w$-\WC\ can be solved in time
\[
 O\left(\prod_{j=1}^t (\min\{k,m_j\}+1)\cdot\poly(|E|)\right).
\]
Consequently, the problem is fixed-parameter tractable with respect to $k+t$ and belongs to XP with respect to $t$. If $b$ is the number of distinct ballots, the problem is fixed-parameter tractable with respect to $k+b$. It can also be solved in $O(2^m\poly(|E|))$ time.
\end{proposition}

\begin{proof}
Enumerate all vectors $x$ with $0\le x_j\le \min\{k,m_j\}$ and $|x|\le k$ in increasing order of $|x|$. Mark the zero vector reachable. If a reachable vector $x$ has $|x|<k$, compute $F(x+\mathbf e_j)-F(x)$ for every $j$ with $x_j<m_j$, where $\mathbf e_j$ is the $j$-th unit vector. Mark each $x+\mathbf e_j$ whose corresponding marginal contribution is maximum. By induction on $|x|$, the marked vectors are precisely those realizable by a greedy sequence: the marginal contribution and availability of a type depend only on $x$, not on the individual candidates selected within that type.

At layer $k$, compute the maximum of $F(x)$ over all feasible vectors and the minimum over the reachable vectors. The given election is well-covered if and only if these two values coincide. The number of vectors is bounded by the stated product, and each requires polynomial time to evaluate and process. The product is at most $(k+1)^t$, and at most $(m+1)^t$. Moreover, $t\le 2^b$. Finally, $\prod_j(m_j+1)\le\prod_j2^{m_j}=2^m$. These bounds yield the stated running times.
\end{proof}

For rules with finitely many positive marginal weights, we can dispense with the committee-size parameter altogether when the number of distinct ballots is small.

\begin{corollary}\label{cor:finite}
For every fixed nonnegative, nonincreasing marginal weight sequence $w$ with finite support, $w$-\WC\ is fixed-parameter tractable with respect to the number $b$ of distinct ballots alone. In particular, this holds for \CCAV.
\end{corollary}
\begin{proof}
Let $q$ be the last index with $w_q>0$, a constant for the fixed rule. Denote the family of distinct ballots by $\mathcal A$. Each greedy inclusion with strictly positive marginal contribution increases
\[
  \sum_{A\in\mathcal A}\min\{q,|S\cap A|\}
\]
by at least one, so at most $bq$ such steps can occur. If no remaining candidate has positive marginal contribution, every ballot $A$ has either at least $q$ representatives or all of its approved candidates already selected. Thus the current committee has score $\sum_{i=1}^{n} f_w(\min\{q,|A_i|\})$, which is a global upper bound and cannot decrease upon further additions. If $k\ge bq$, all greedy sequences attain this upper bound by step $k$: either a zero-marginal step occurs or all $bq$ increases have occurred, in which case every distinct ballot already has $q$ representatives. Hence these instances are yes-instances. Otherwise $k<bq$, and Proposition~\ref{prop:types} gives an FPT algorithm in $b$, since $q$ is fixed.
\end{proof}

The algorithm does not enumerate sequences of candidates, which can number more than exponentially many in $m$; it merges greedy paths whenever they reach the same count vector. A direct enumeration of committees and reachable subsets of size at most $k$ also yields an XP algorithm parameterized by $k$. Table~\ref{tab:summary} summarizes the complexity results for nonconstant diminishing-weight rules.

\begin{table}[htbp]
\centering
\small
\begin{tabular}{@{}p{0.40\linewidth}
                   p{0.33\linewidth}
                   p{0.16\linewidth}@{}}
\toprule
Restriction or parameter & Result & Reference\\
\midrule
Unrestricted elections
& \coNP-complete; \coW[2]-hard in $k$
& Corollary~\ref{cor:dichotomy}\\

Maximum ballot size at most $r$
& Always well-covered
& Section~\ref{sec:graph}\\

Maximum ballot size at most $r+1$
& \coNP-complete; \coW[2]-hard in $k$
& Theorem~\ref{thm:W2}\\

An optimal committee supplied
& \coNP-complete; \coW[2]-hard in $k$
& Theorem~\ref{thm:W2}\\

No greedy ties
& \coNP-complete; \coW[1]-hard in $k$
& Theorem~\ref{thm:unique}\\

Laminar ballots or candidate supports
& Always well-covered
& Corollary~\ref{cor:dichotomy} and Theorem~\ref{thm:laminar-supports}\\

Graph-derived elections from $K_{s,s}$-free graphs,
$h+s$
& \FPT
& Proposition~\ref{prop:degree}\\

Candidate types $t$ and committee size $k$
& \FPT
& Proposition~\ref{prop:types}\\

Distinct ballots $b$, finite-support rule
& \FPT
& Corollary~\ref{cor:finite}\\
\bottomrule
\end{tabular}
\caption{Summary for a fixed nonconstant diminishing-weight
rule. Here $r$ is the length of the initial constant segment
of its marginal weights. The complement of the unrestricted
problem is in \W[P] for parameter $k$ by
Observation~\ref{prop:upper}.}
\label{tab:summary}
\end{table}

\section{Beyond nonincreasing marginal weights}\label{sec:increasing}

Although nonincreasing marginal weights are standard for Thiele rules, one may also allow a general nonnegative marginal weight sequence, for instance to model complementarities. Observation~\ref{prop:upper} and Lemma~\ref{lem:representation} do not rely on nonincreasing weights. Moreover, Theorems~\ref{thm:W2} and~\ref{thm:unique} only require that the first weight differing from $1$ is smaller than $1$. It remains to address the case $w_{r+1}>1$.

\begin{theorem}\label{thm:increase}
Let $w$ be a fixed nonnegative rational marginal weight sequence as in Section~\ref{sec:prelim}, with $w_{r+1}>1$. Then $w$-\WC\ is \coNP-complete and \coW[1]-hard parameterized by $k$, even when every greedy round has a unique maximizing candidate and each ballot approves at most $r+1$ candidates.
\end{theorem}
\begin{proof}
Set $\gamma=w_{r+1}-1>0$. We reduce from \textsc{Clique}, which is NP-complete and \W[1]-complete parameterized by the clique size \citep{CyganEtAl2015}. Given a graph $G=(U,F)$ and a target clique size $h$ with $2\le h\le |U|$, let $H_X$ be the graph on a disjoint set $X$ of $h$ vertices obtained by deleting one edge from a complete graph. Let $G'$ be the \emph{disjoint union} of $G$ and $H_X$. Put $N=|U|+h$, choose a bijection $p:U\cup X\to\{1,\ldots,N\}$ with every vertex of $X$ ranked above every vertex of $U$, and set $D=\max(1,\max_v d_{G'}(v))$. Choose a positive integer $L$ such that $\gamma L>hN$. Construct the election by Lemma~\ref{lem:representation}, of size $k=h+r-1$.

Since $\delta=-\gamma$, after selecting $B$ the objective~\eqref{eq:graphscore} rewards induced edges and the greedy procedure maximizes the number of selected neighbors, breaking ties by the distinct values of $p$. The first selected vertex is in $X$. As long as only vertices from $X$ have been selected and some candidate of $X$ remains, every vertex of $U$ has zero selected neighbors, while every remaining vertex of $X$ has a nonnegative number of selected neighbors and strictly greater priority. Thus the unique greedy committee is $B\cup X$.

The set $X$ induces $\binom h2-1$ edges and has the maximum possible priority sum among $h$-vertex sets. If $G$ has an $h$-clique, its extra edge yields a score improvement of at least $\gamma L-hN>0$ over the greedy committee. Conversely, if $G$ has no $h$-clique, the disjoint union $G'$ has none either: no clique of size at least two can meet both components and $X$ is missing an edge. Then every $h$-vertex set induces at most $\binom h2-1$ edges, and $X$ also has the highest priority sum. It follows that $B\cup X$ is optimal. The desired equivalence with the complement of well-coveredness follows. The reduction is polynomial-time and maps $h$ to $h+r-1$. Membership in \coNP\ follows from Observation~\ref{prop:upper}.
\end{proof}

\begin{corollary}[General normalized-weight dichotomy]\label{cor:general}
For every fixed nonnegative rational marginal weight sequence with $w_1=1$ and polynomial-time computable weights, $w$-\WC\ is trivial if $w$ is constant, and \coNP-complete otherwise. In the latter case hardness holds for maximum ballot size $r+1$ even when the greedy choices are unique.
\end{corollary}
\begin{proof}
The constant case follows from Observation~\ref{prop:upper}. For a nonconstant $w$, the first deviation from $1$ is either a decrease or an increase, so Theorem~\ref{thm:unique} or Theorem~\ref{thm:increase} applies, respectively.
\end{proof}

The laminar-ballot sufficient condition does not extend to such arbitrary weights. For example, take $w_1=1$, $w_2=3$, and candidates $a,b,c$. Let there be two voters approving $\{a\}$ and one voter approving $\{b,c\}$. At size two, the unique first choice is $a$, and either greedy committee has score $3$. The committee $\{b,c\}$ has score $4$. The two distinct ballots are disjoint, and hence laminar.

\section{Conclusion}

We have studied when sequential Thiele rules are exact on individual approval-based multiwinner elections. Our main result is a dichotomy showing that recognizing this property is computationally intractable for every fixed normalized Thiele rule with nonconstant marginal weights, unlike Approval Voting. This holds even when greedy selection is unambiguous, and, for rules with an initial marginal-weight decrease, hardness persists even if an optimal committee is known. The latter case is closely related to maximal independent sets in graphs, providing both a structural interpretation and parameterized hardness results. The graph characterization also yields fixed-parameter
tractability results for graph-derived elections from
biclique-free graph classes.

Several questions remain. For general diminishing-weight rules, the parameterized complexity for the committee size lies between \W[2]-hardness and membership in \W[P] for the complement; closing this gap, and determining the precise parameterized complexity under the unique-run restriction, would be interesting. The complexity of recognizing uniform well-coveredness, i.e., demanding greedy exactness simultaneously at all committee sizes, is another natural direction. A no-instance has a polynomial certificate consisting of a committee size, a greedy sequence and a better committee, so this problem is in \coNP, but our fixed-size hardness results do not by themselves establish its hardness. Finally, the graph characterization for $h\le\alpha(G)$ and the two laminarity results suggest studying additional preference domains that ensure greedy optimality, especially domains permitting structured overlaps among approval ballots.

\end{document}